\documentclass[sigconf,screen,nonacm]{acmart}
\usepackage{booktabs}
\usepackage{array}
\setcopyright{none}
\begin{document}

\title[Achievement Rates When Games Join PlayStation Plus or Xbox Game Pass]{%
What Happens to Achievement Rates When Games Join PlayStation Plus or Xbox Game Pass?}

\subtitle{\texorpdfstring{\normalfont\small Author's accepted manuscript, CHI~2027 \enspace$\cdot$\enspace
\url{https://doi.org/10.1145/3856830.3876112} \enspace$\cdot$\enspace
\href{https://creativecommons.org/licenses/by/4.0/}{CC BY 4.0}}{Author's accepted manuscript, CHI 2027}}

\author{Haewoon Kwak}
\orcid{0000-0003-1418-0834}
\affiliation{%
  \department{Luddy School of Informatics, Computing, and Engineering}
  \institution{Indiana University Bloomington}
  \city{Bloomington}
  \state{Indiana}
  \country{USA}}
\email{hwkwak@iu.edu}

\begin{abstract}
Achievement completion rates are often read as stable game properties, but
they describe whichever accounts the platform has counted so far.
Using over
19,100 Wayback Machine captures, we compare games entering two
subscription services, PlayStation~Plus and Xbox Game~Pass, with matched
controls. Archives and matching retain 131 of 570 linked paid PlayStation entries.
For $52${} games at first subscription exposure, a frame defined after initial
exploratory analysis, completion changes by $-7.10$pp{} ($-35\%${} of
baseline), and $-3.36$pp{} across all 131. The decline appears within 90 days,
persists after exit, and is smaller for a game's most commonly earned
achievements. A smaller Xbox replication agrees in direction. As achievements
cannot be un-earned, a falling rate signals accounts new to the game with below-average
attainment. As quasi-experi\-mental associations, they mean that studies using
completion rates as difficulty or engagement measures should report each
rate's population, observation date, and catalog history.
\end{abstract}



\maketitle

\section{Introduction}
PlayStation trophies and Xbox achievements serve players as markers of skill
and status \cite{jakobsson2011achievement,cruz2017need}. The two names denote
the same mechanism, and we use them interchangeably. Players earn them by
fulfilling certain conditions, such as finishing the main story, collecting
every hidden item, or defeating enemies with a specific weapon. Platforms
display each one's completion rate, the share of a population that has earned
it, as its rarity \cite{sony2018trophyrarity,xbox2016rarity}, and researchers
use the rates as standard behavioral telemetry
\cite{kwak2022trophy,bailey2019completion}. Such traces can look like stable
properties of games and players, yet a completion rate is a fraction whose
denominator the platform defines and can change through distribution.

Game subscription services, such as Xbox Game~Pass and PlayStation~Plus, change
how games are distributed by offering libraries of thousands of titles at no
additional charge to subscribers, who can try games they would not otherwise
buy. These subscribers, however, may differ from those who bought a game at
full price at release. How do a game's public completion rates change when
these subscribers arrive? A game and its achievements can stay exactly the
same while its distribution changes. What can change with it is the
population behind each rate. Players have already noticed falling rates and proposed
remedies such as a minimum-playtime threshold \cite{resetera2022rare}. We call
a rate that falls because the represented population grows faster than the
set of earners \emph{dilution}, and the newly represented accounts
\emph{entrants}.

Games research uses completion rates to represent how much of a game its
players experience. Bailey and Miyata derive advice for project scope from
Steam's global unlock rates \cite{bailey2019completion}, Cunha et al.\ read the
decay of unlock rates down an achievement list as a persistence dynamic
\cite{cunha2024complexity}, and Lundblade reads global completion statistics
as evidence that an achievement shaped play \cite{lundblade2021crowning}. Each
inference assumes that the population behind the rate is stable, an
assumption that dilution violates. At the start of 2022, Children of Morta
showed a mean platform completion rate of $38.0\%$, well above the $27.4\%$ of
The Order: 1886. By 2025 the ranking had reversed ($21\%$ against $27\%$).
Children of Morta entered PlayStation~Plus Extra in June~2022, while The
Order: 1886 appears in none of the catalogs or giveaways we audited. A study
selecting games by completion would rank the two in opposite orders depending
on the year of capture.

Dilution-like phenomena have been observed in other domains. After a book
award or a free giveaway, a book's Goodreads ratings fall as its readership
broadens \cite{kovacs2014paradox,zhu2026monetizing}, and Yelp ratings fall
after a daily deal \cite{byers2012dailydeals}. Because these ratings are
voluntary evaluations, a decline can also reflect harsher raters or changed
treatment, and silent users who never rate are not counted. A completion rate
differs in two ways that narrow how a fall can be read. Its denominator is
every account the platform counts for the game, and earned trophies cannot be
lost. A falling rate therefore points to accounts new to the game with below-average
attainment (Section~\ref{sec:metrics} gives the conditions). Measuring such a
fall, however, requires completion rates \emph{before} entry, which no platform publishes. In
this work, we reconstruct them from more than 19,100 Wayback Machine
captures of trophy-tracking sites, recover catalog-membership histories from
archived catalog lists, and estimate matched difference-in-differences on both
PlayStation Plus Extra's June~2022 bulk relaunch and its later monthly
additions and on Game~Pass's rolling additions.

The research uses of completion rates described above each depend on a
different property of the change. Comparing games requires knowing how large
it is. Using a rate captured long after entry, or after a game has left the
catalog, requires knowing when the change appears and whether it lasts.
Reading a falling rate as evidence about players requires knowing what it
implies about the accounts that joined, and reading the decay down a list as
persistence requires knowing how the decline is distributed within lists and
across games. We therefore ask four research questions.
\begin{itemize}
\item \textbf{RQ1} (size): How much does a game's completion rate change when
the game first enters a subscription catalog?
\item \textbf{RQ2} (timing and persistence): How soon after entry does the
change appear, and does it persist while the game stays in the catalog and
after it leaves?
\item \textbf{RQ3} (entrants): What does the decline imply about the accounts
that joined the denominator?
\item \textbf{RQ4} (concentration): How is the decline distributed across a
game's trophy list and across games?
\end{itemize}

We answer the four questions within our matched samples. First (RQ1),
completion changes by $-7.10$pp{} (percentage points; $-35\%${} of baseline) at a game's
first subscription exposure, our \emph{primary frame} of $52${} PlayStation games
and their matched controls. Over all 131 PlayStation games with matched
controls (the \emph{full frame}), the change is $-3.36$pp{}, as more than half of
these games had already reached players through earlier programs and
decline little. A smaller Xbox replication estimates $-9.02$pp{} ($-30\%${})
with a wide interval. Second (RQ2), the decline is visible within 90 days,
widens rather than recovers in games observed again while still in the catalog, and, on
PlayStation, shows no detectable rebound after exit. Third (RQ3), entering games gain two to three times the
growth in users on achievement-tracking sites of matched controls, and the decline implies that the
treated games' represented populations grew by at least $13\%${}
on average ($46\%${} at first exposure). Rates computed over the users of
achievement-focused tracker sites decline less, $-8\%${} against
$-19\%${} on PlayStation and $-17\%${} against $-30\%${} on Xbox.
Fourth (RQ4), the proportional decline grows from $-8\%$ for a game's most
commonly earned trophy to about $-20\%$ beyond the tenth ($-14\%$ to $-37\%$ in
the primary frame). Across games, the decline is unequal and larger where the
tracked audience grew more.

Our contributions are threefold. The first, and the primary one for HCI, is a
measurement result. Achievement completion rates depend on a game's
distribution history because the populations they represent change. Beyond the
general principle that a metric's value depends on its population, we show how
large the change is (about a third of baseline at first exposure, enough to
change the displayed rarity category of nearly a third of trophies), that it
persists after exit, that it is much smaller at a repeated exposure,
and that it falls unevenly across a game's list. A completion rate should
therefore be reported with its population, observation date, and catalog
history. Second, because the rate is cumulative over all counted accounts,
including those that earn nothing, we turn a falling rate into a lower bound on
the growth of the population behind it. Rating studies cannot draw such a bound
because they observe only those who rate. Third, we propose a reusable archival
matched-event pipeline for auditing mutable platform metrics without platform
cooperation. It combines two established methods, matched
difference-in-differences and Wayback reconstruction, with two new components,
month-level catalog histories and per-trophy pre-entry baselines recovered from
archived third-party trackers.
Replication materials are available at \url{https://github.com/haewoon/game-subscriptions-and-achievements}.

\section{Related Work}

\subsection{Achievements and Trophies as Signals and Motivators}
\label{sec:rw-achievements}
Achievements are both designed objects and social signals. They descend from
high-score tables \cite{medler2009generations}, carry social as well as
instrumental value
\cite{wang2011reward,phillips2015redefining,montola2009applying}, and have been
formalized as design patterns \cite{hamari2011framework}. Jakobsson's
ethnography of the Xbox~360 Gamerscore community identified casuals, hunters,
and completists, for whom achievements organize play itself
\cite{jakobsson2011achievement}. Console players report meta-game rewards
driving status, self-esteem, and a felt compulsion toward completion
\cite{cruz2017need,baskaran2024playing}, and trophy-hunting communities form a
durable, self-selected high-intent population
\cite{mayrhofer2026trophies,jukic2024phenomenon}. Most directly, Kwak
assembled a large PSNProfiles-derived dataset of trophies and completion rates,
documenting higher trophy engagement in the tracker community than in the full
player population \cite{kwak2022trophy}. Our matched design asks how those
populations respond to catalog entry.

In player research grounded in self-determination theory, the sense of
achievement corresponds most closely to competence need satisfaction, which
Ryan et al.\ place among the central satisfactions of play and which HCI games
research discusses more than any other need
\cite{ryan2006motivational,tyack2020sdt}. Competence is thought to arise from
success at optimally challenging tasks
\cite{ryan2006motivational,denisova2020corgis}. Badges, leaderboards, and
performance graphs together raise it slightly \cite{sailer2017gamification},
and achievements with harder thresholds raise performance more than easy ones,
though not motivation \cite{groening2019achievement}. Player-experience
research measures perceived challenge by self-report and separates it from a
task's objective difficulty, its probability of failure
\cite{denisova2020corgis}. A public completion rate is neither. It is the share
of a population that has earned a trophy, which platforms
present as rarity and researchers read as evidence of how far players progress
\cite{bailey2019completion,cunha2024complexity}. When that population changes,
both readings change while the trophy stays the same. Whether a diluted rate
alters players' felt competence remains open. We show that this public signal
shifts when a game enters a subscription catalog.

\subsection{Game Completion and Abandonment}
Most players do not finish games. Mean per-game completion in a large Steam
sample is roughly $14\%$ \cite{bailey2019completion}, playtime is extremely
right-skewed \cite{sifa2015largescale}, and per-achievement completion decays
regularly across a game's list \cite{cunha2024complexity}. Churn models
\cite{hadiji2014churn,viljanen2018playtime,roohi2020predicting}, survival
analyses of difficulty and retention \cite{allart2016design,allart2017difficulty},
and evidence that early achievement progress and friendships predict retention
\cite{park2017achievement} all build on individual players' in-game telemetry.
We use only publicly available aggregate completion rates, with no individual
sessions or playtime. With these rates, we ask what a catalog entry's decline
implies about entrants' aggregate attainment by contrasting platform and
tracker populations (Section~\ref{sec:metrics}) and by comparing the decline
across a game's trophy list.

\subsection{Subscription Platforms and Business Models}
Bundles of low-marginal-cost goods push the marginal item's price to zero
\cite{bakos1999bundling,danaher2014bundling}, a price that triggers
disproportionate uptake \cite{shampanier2007zero}, and two-sided platforms
subsidize one side to grow the other
\cite{rochet2003platform,nieborg2018platformization}. Empirical research in
marketing and economics studies the rise of the subscription model in the game
industry \cite{vancrombrugge2025rise}, daily engagement in Xbox user panels,
where catalog release is its strongest single determinant
\cite{vancrombrugge2025engagement}, and the welfare and demand effects of
Game~Pass \cite{lu2024welfare,chan2020estimating}. Our question is how a public,
title-level metric changes when a game enters a catalog. Free-to-play (F2P) research
is the nearest analogue \cite{meng2021freemium,lee2024paying}, but F2P
entangles price with design, whereas catalog entry changes access alone.
Choice-overload accounts predict lower commitment to each item when options
abound \cite{iyengar2000choice}. In a catalog, this would add accounts that
earn little to a game's denominator, one route to dilution.

\subsection{Exposure Events and the Validity of Public Metrics}
Events that broaden a product's audience are known to move its public ratings.
After a book wins a major prize, its Goodreads readership shifts toward readers
whose past ratings predict a poorer fit, and winners' ratings fall $0.17$ stars
relative to matched finalists, while readers who had shelved the book before
the award show no decline \cite{kovacs2014paradox}. Free Goodreads giveaways
raise a book's rating volume and lower its average \cite{zhu2026monetizing}.
Groupon deals bring a surge of Yelp reviews and a lower mean rating
\cite{byers2012dailydeals}, which a root-cause analysis traces to deal
customers trying unfamiliar businesses and to merchants' treatment of them as
well as to who rates \cite{byers2012groupon}. App price promotions are followed
by lower ratings that grow with the discount \cite{liu2025price}. Earlier work
attributes declining ratings over a product's life to early buyers fitting it
better \cite{li2008selfselection} and models price as a filter on who buys and
reviews, one that nearly vanishes when acquisition is costless
\cite{hu2017selfselection}.

Open online courses offer the closest metric. In nine HarvardX courses, $5.0\%$ of all registrants earned a
certificate against $19.5\%$ of those who intended to, and Reich proposes
intention-conditioned rates as one indicator among several
\cite{reich2014mooc,kizilcec2013deconstructing}. Game platforms such as Steam already govern
review populations in this way. Steam's review score excludes key-activated
copies and players on a free weekend
\cite{valve2016reviews,valve2026freeweekends}. The rating studies above observe
voluntary evaluations. Where they characterize the new raters, they do so
from rating or review histories \cite{kovacs2014paradox,byers2012groupon},
and the audience that never rates stays unobserved. A cumulative completion
rate counts every account and can fall only through entrants with
below-average attainment, which lets our design bound the growth of that
population (Section~\ref{sec:metrics}).

Research on digital trace data warns that platform populations are not
stable measurement instruments
\cite{boyd2012critical,tufekci2014big,ruths2014social,olteanu2019social}.
Google Flu Trends drifted as the platform beneath the signal changed
\cite{lazer2014parable}, and public metrics reshape what they measure
\cite{espeland2007rankings}. We document a related pattern in games, where a
public completion rate falls after a catalog entry. Methodologically, we draw
on validations of the Wayback Machine as a retrospective source
\cite{ainsworth2011how,salaheldeen2012losing,hale2017live,murphy2007take,arora2016wayback,lerner2016internet}
and on causal-inference practice in HCI and social computing
\cite{matias2016going,chandrasekharan2017you,chandrasekharan2022quarantined}.

\section{Background}

\subsection{PlayStation~Plus, Xbox Game~Pass, and Earlier Programs}
\label{sec:catalogs}
In June~2022, Sony restructured PlayStation~Plus into three tiers. The Extra
and Premium tiers added a catalog of several hundred games that subscribers
can download or stream at no additional charge \cite{playstation2026catalog}.
The bulk catalog launched by region between May~24 and June~23, with the
Americas on June~13 \cite{playstation2022rollout}, and titles have entered and
left it monthly since (we call the June~2022 cohorts the \emph{bulk relaunch}
and later entries \emph{monthly additions}, distinct from the monthly-game
program below). Xbox Game~Pass has operated a comparable catalog since
2017 on a purely rolling basis \cite{xbox2017gamepass}.

Two earlier programs could expose a game to subscribers before its Extra
entry. These are the monthly PlayStation~Plus games (now the Essential tier;
hereafter the \emph{monthly-game program}) and PlayStation~Now (PS~Now), which
Sony folded into the Premium tier in June~2022. Two further channels put games
in players' hands without a catalog entry, the PS~Plus Collection, which gave
members on PS5 twenty PS4 games from November~2020 to May~2023
\cite{pushsquare2020collection}, and the free-to-keep Play at Home giveaways of
2020 and 2021 \cite{playstation2020playathome,playstation2021playathome}. We call exposure through any of these four programs, subscription or giveaway, \emph{prior exposure}. We count a giveaway as exposure because it puts the game in the same accounts. Our primary estimand is the change associated with a game's \emph{first} subscription exposure, which on PlayStation excludes Extra entries of games with prior exposure (Section~\ref{sec:frames}). On
Xbox, the bundled EA~Play catalog and the monthly Games with Gold program
(2013--2023) could expose a game before its Game~Pass entry. Both platforms
state that catalog availability varies by region and plan
\cite{playstation2022rollout,playstation2026games,xbox2026catalogavailability}.

\subsection{Completion Metrics}
\label{sec:metrics}
We study the completion rate of each trophy. Both platforms have the same
two-layer structure, a broad platform population and a narrower tracker
population. The outer layer, which we call the \emph{platform rate} and use as
the primary metric, is computed by the platform holder, Sony or Microsoft, over
its title population. We read it from Sony's rarity figure as reported by
PSNProfiles \cite{kwak2022trophy} and from TrueAchievements' Global Xbox unlock
percentage. Sony describes rarity as the percentage of players who own a game and have earned a
trophy, and a game can have a trophy record with zero trophies, but Sony does
not say whether access, download, streaming, or first launch registers an
account \cite{sony2018trophyrarity,playstation2026trophies}. Xbox defines the
denominator as the unique users of a title
\cite{xbox2016rarity,microsoft2025rarity,microsoft2025raritycategory}. We
therefore use the neutral term \emph{platform title population}. Both rates can
include users with no unlocks, but neither platform confirms that catalog
access alone enters the denominator.

The inner layer, the \emph{tracker rate}, is computed by a third-party
achievement-tracking site over the profiles that users have chosen to add to
the site and that hold a visible record for the title. It describes an
enthusiast population, running a median $+11.7$pp above the platform rate on
PlayStation and $+14.1$pp on Xbox before any treatment, consistent with prior
work \cite{kwak2022trophy}. Catalog entrants reach this population only when
their profiles are added to the site.

Two arithmetic properties of these rates bound what any decline can mean.
First, since an earned trophy cannot be un-earned, play never lowers a rate's
numerator. Second, the denominator can shrink only if the platform removes
accounts. The one documented removal path is a PlayStation user deleting a
game record that holds no trophies \cite{playstation2026trophies}, which removes
non-earners and raises the rate. We found no documented removal path for the
Xbox denominator. Even if account closures lower the numerator or denominator,
they are not tied to catalog entry and affect treated and matched control games
alike, canceling in the matched contrast. Given these two properties, a falling
completion rate requires that accounts with below-average attainment entered
the represented population faster than existing accounts (\emph{incumbents})
earned the trophy. We call this requirement the \emph{accounting condition}. It concerns a
rate's absolute decline, and the matched contrast carries the same implication
when control rates do not rise over the window, as here. Applied to observed
rates, the argument further assumes that the platform does not change its
computation over the window and that capture lag does not differ between
treated and control pages, both of which Section~\ref{sec:limits} examines.
The open questions are therefore whether the entrants' arrival coincides with
catalog entry, how they compare with achievement-focused tracker populations,
and how their aggregate attainment is distributed across a game's list.

\section{Method}
\label{sec:method}
\subsection{Data and Sample Construction}
\label{sec:data}
As neither platform publishes a list of past catalog membership, we reconstruct
it from current and archived lists (Supplementary Section~S7 details the
sources). For
PlayStation~Plus, ``Added'' dates and platform/region variants come from
TrueTrophies' current list \cite{truetrophies2026extra}, and $44$ monthly
captures of Push Square's catalog guide \cite{pushsquare2026catalog} recover
removed titles and their month-level spells. The monthly-game program comes
from TrueTrophies' dated monthly list \cite{truetrophies2026monthly} and PS~Now
from archived lists and PlayStation Blog posts
\cite{pushsquare2022psnow,wikipedia2020psnow,playstation2021psnow}. For
Game~Pass we rebuild a month-by-game membership matrix from $95$ captures
(2017--2026) of TrueAchievements' console list
\cite{trueachievements2026gamepass}, because that list displays a game's
\emph{latest re-entry} as its ``Added'' date. We restrict Game~Pass treatment to
first additions from 2020 to mid-2024, since TrueAchievements' completion
metric is poorly archived before 2020, and exclude games reachable earlier
through EA~Play and day-one releases, which have no pre-period. We date
each matched treated game by its first console Game~Pass entry in Xbox
announcements (Supplementary Section~S7). Games with
Gold histories are examined as a sensitivity check (Supplementary Sections~S5
and~S7).

A game released on both PlayStation~4 and PlayStation~5, or in several regions,
may keep a
separate trophy list for each platform or region. As our catalog records
do not specify which version subscribers received, we link each catalog title
to the PSNProfiles trophy-list page with the best archival coverage. On Xbox,
the link is clearer because the same TrueAchievements identifier (slug) is used
for both catalog membership and the achievement statistics. Xbox Play Anywhere
titles, however, share one title ID between their console and PC releases, and
their rates can combine both user groups
\cite{microsoft2026crossplatformachievements}.

For completion rates, we enumerated historical captures of game and achievement
pages through the Wayback Machine's CDX index and parsed per-trophy rates from
each capture across the sites' markup generations. An independent DOM check of
59 stored pages matched all 2,539 displayed rate values. Because neither
platform publishes its denominator, we also parsed each site's audience count
for a game, its \emph{tracked audience}. On PSNProfiles it is the game's
``owners''. On TrueAchievements we recover it from each archived achievement
page as the number of tracked gamers who earned the achievement divided by
its unlock percentage.

A treated game together with its matched controls forms a \emph{cohort}. As
web archives are partial and irregularly timed
\cite{ainsworth2011how,hale2017live}, we map each game to its last pre-entry
snapshot and one post-entry snapshot inside the windows of
Table~\ref{tab:design}. The pre-entry window is longer on Game~Pass, where
captures are sparser, and the $[30,400]$-day post-entry window also screens
controls for archival coverage. On PlayStation, the gap between the reference
date and the selected post-entry snapshot has a median of 192 days across
matched game--cohort pairs (223 for treated games, 178 for controls). For the
entry estimates, a treated game and its controls are observed only until the
treated game first leaves the catalog, including games that later returned;
Section~\ref{sec:shock} follows removed games past exit separately. Catalog
changes take effect on a monthly update day, and we date each entry and exit
to the update day between the two monthly captures that bracket it, to the
earliest possible day where that day is not unique, or to documented dates
where announcements give them (Supplementary Section~S7).

\begin{figure*}
  \centering
  \includegraphics[width=\linewidth]{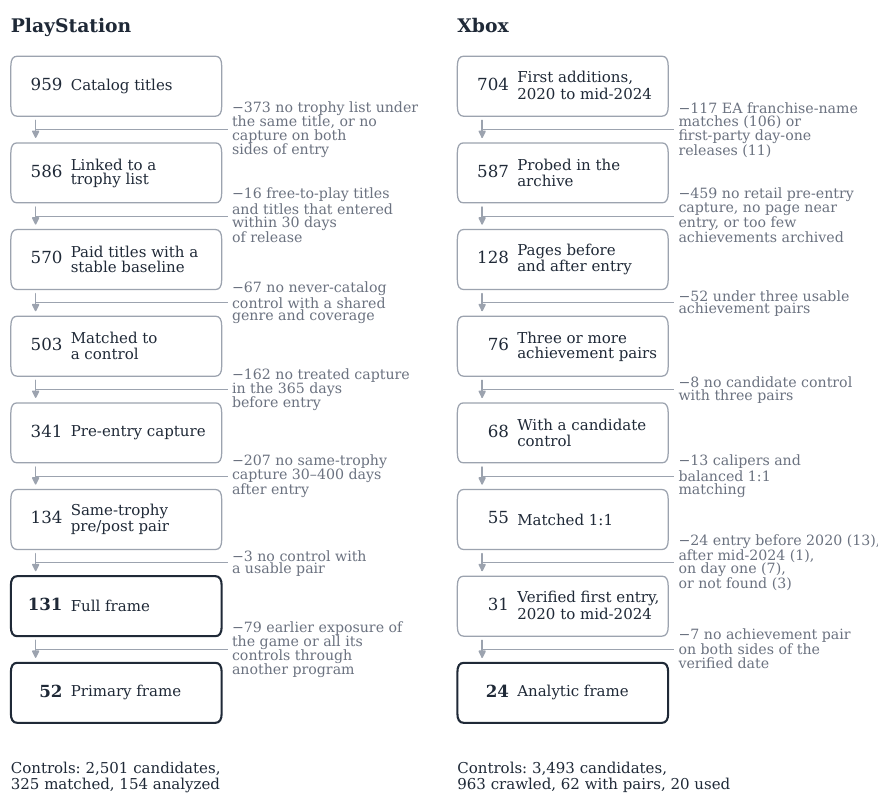}%
  \Description{Two flow diagrams side by side.
  PlayStation: 959 catalog titles; 373 without a trophy list under the same
  title or without a capture on both sides of entry leave 586 linked to a
  trophy list; 16 free-to-play titles or titles that entered within 30 days
  of release leave 570; 67 without a matched control leave 503; 162 without a treated
  capture within 365 days before entry leave 341; 207 without a same-trophy
  capture 30 to 400 days after entry leave 134; 3 without a control with a
  usable pair leave the full frame of 131 cohorts; 79 with earlier exposure
  of the game or all its controls leave the primary frame of 52 cohorts. Controls:
  2,501 candidates, 325 matched, 154 in the analytic sample. Xbox: 704 first
  Game Pass additions from January 2020 to June 2024; 106 EA franchise-name
  matches (10 of them not EA titles) and 11 first-party day-one titles leave
  587; 459 without retail pre-entry
  capture, a page near entry, or three archived achievements leave 128; 52
  with fewer than three achievement pairs leave 76; 8 without a candidate
  control leave 68; 13 lost to calipers and balanced matching leave 55
  matched; 24 whose verified first Game Pass entry falls before 2020 (13),
  after mid-2024 (1), on day one (7), or was not found (3) leave 31; 7
  without an achievement pair on both sides of the verified date leave 24
  analytic cohorts. Controls: 3,493 candidates, 963 with a crawled game
  page, 62 with three achievement pairs around an entry, 20 used.}
  \caption{Sample construction on both platforms. Each step lists the
  games excluded and why; bold boxes are the analysis frames.}
  \label{fig:flow}
\end{figure*}

Figure~\ref{fig:flow} traces both platforms from their
starting frames to the analytic cohorts, with the number excluded and the
reason at each stage. The reconstructed PlayStation catalog lists $959$
titles. We linked $586${} of them to a PSNProfiles trophy list under the
same title with archived captures before and after entry. Of the other $373$,
$179$ have no such list and $194$ lack a capture on one side of entry. Nine
free-to-play titles, already priced at zero, and seven titles that entered the
catalog within 30 days of release, whose pre-entry rates are not yet a stable
baseline, are dropped. We
keep the 131 PlayStation cohorts with a same-trophy pre/post pair for both
the treated game and a matched control ($154${} controls, about
14,600 captures in all). For Xbox, we start from $704$ first Game~Pass
additions and keep $24${} cohorts, losing most for lack of archived
achievement pages on both sides of entry.

\begin{table*}
\caption{Study design on the two platforms. Both use a treated game's first
Extra or Game~Pass entry as the event, matched never-catalog controls that inherit the
entry date as a reference date, and one pre-entry and one post-entry archived
capture per game on PlayStation and per achievement on Xbox.}
\label{tab:design}
\Description{Two columns compare PlayStation Plus and Xbox Game Pass from catalog
reconstruction through matching and analysis. PlayStation uses up to two
controls per treated game and selects the capture closest to day 210 in the 30
to 400 days after entry. Xbox uses one control and the last capture in that
window. PlayStation retains 52 first-exposure cohorts out of 131 total. Xbox
retains 24 cohorts.}
\small
\centering
\begin{tabular}{l>{\raggedright\arraybackslash}p{0.36\linewidth}>{\raggedright\arraybackslash}p{0.33\linewidth}}
\toprule
Design element & PlayStation Plus (Extra/Premium) & Xbox Game~Pass (console) \\
\midrule
Catalog history & TrueTrophies current list; 44 Push Square guide captures for removed titles (month-level) & 95 TrueAchievements list captures, 2017--2026; first adds 2020 to mid-2024 only, each dated by its first console entry in Xbox announcements \\
Outcome pages & PSNProfiles trophy lists & TrueAchievements achievement lists \\
Platform rate & Sony rarity over the PSN title population & Global Xbox unlock rate over unique title users \\
Tracker rate & Profiles tracked by PSNProfiles & Gamers tracked by TrueAchievements \\
Pre snapshot & Last capture $\le 365$ days before entry & Last capture $\le 500$ days before entry \\
Post snapshot & Nearest to day 210 within $[30,400]$ days & Last within $[30,400]$ days \\
Exit censoring & Treated game and its controls censored at the treated game's exit & Not applied; dropping the 8 treated and 7 control observations after exit (2 cohorts) gives $-7.06$pp (Supplementary Section~S7) \\
Control pool & 2,501 games with no Extra or other-tier listing (name screening) & 3,493 never-catalog games (EA Play excluded); 963 crawled, 62 with three achievement pairs around an entry \\
Matching & Up to 2 per treated game; shared genre; distance on genre, release year, log audience, mean completion & 1:1 maximum-cardinality; calipers of 15\,pp completion and 5 years age; aggregate balance constraints \\
Control reuse & Across cohorts; $154${} distinct controls & At most 2 cohorts; $20${} distinct controls \\
Analytic sample (primary) & Primary frame (first exposure): $52${} cohorts, $120${} games, 5,400 trophy units & $24${} cohorts, $44${} games, $257${} achievement units \\
Analytic sample (full) & Full frame (all identified entries): $131${} cohorts, $285${} games, 15,516 trophy units & Single frame (EA~Play excluded by construction; Games with Gold history checked in Table~\ref{tab:robust}) \\
Clustering & Game ($120${} primary; $285${} full) & Game ($44${}) \\
\bottomrule
\end{tabular}
\end{table*}

\subsection{Matching and Estimation}
\label{sec:matching}
Table~\ref{tab:design} summarizes the matching on both platforms. On
PlayStation, the 2,501 candidate controls never appeared in the Extra
catalog or, by name, in the current lists of the other tiers. A separate
title-level match against the historical lists of the four earlier programs
flags 22 of the 154 analytic controls. The primary frame contains none of them
(Section~\ref{sec:frames}), and Table~\ref{tab:robust} reports the full
frame without them. Matching uses each candidate's earliest archived
audience and completion values, and Table~\ref{tab:balance} reports balance
on the last pre-entry values that enter the analysis. On Xbox, we match on
time-invariant metadata and the last strictly pre-entry Global Xbox rates.
The $1{:}1$ match keeps as many pairs as the calipers of
Table~\ref{tab:design} allow and imposes aggregate balance on baseline
completion, age, common genres, and archived content indicators. In the
$24${} analytic cohorts, the largest absolute standardized mean difference
(SMD) is $0.29$ (Table~\ref{tab:balance}), and adding the matching covariates
to the game-level estimate leaves it at $-8.93$pp ($[-15.81,-2.04]$).

\begin{table}
\caption{Standardized mean differences (SMD) after matching in the
PlayStation (PS) full and primary frames and on Xbox; values around $|0.10|$ are conventionally small. PS values use the 219 and 80 retained control pairs (214 and 78 with release dates); the platform rate is the mean pre-entry trophy rate of each game. Xbox values use the 24 analytic cohorts at the verified entry dates, with game age recomputed at that date and the pre-entry rate averaged over each game's analytic achievements; the match balanced genres in aggregate and left individual pairs unconstrained.}
\label{tab:balance}
\Description{Rows compare treated and control games on eight characteristics. The largest
absolute standardized differences are 0.13 for release year in the full
PlayStation sample, 0.29 for release year in the primary sample, and 0.29 for
the live-service proxy on Xbox. Dashes indicate comparisons not reported for
that sample.}
\small
\centering
\begin{tabular}{@{}lrrr@{}}
\toprule
Covariate & PS full & PS primary & Xbox \\
\midrule
Pre-entry platform rate & $-0.11$ & $-0.14$ & $-0.04$ \\
Tracker average completion & $-0.06$ & $-0.19$ & --- \\
Audience size & $+0.07$ & $-0.09$ & --- \\
Release year / game age & $+0.13$ & $+0.29$ & $-0.10$ \\
Online-achievement indicator & --- & --- & $-0.16$ \\
Multiplayer-achievement indicator & --- & --- & $-0.25$ \\
Live-service proxy & --- & --- & $-0.29$ \\
Common genre indicators, max $|\mathrm{SMD}|$ & --- & --- & $0.22$ \\
\bottomrule
\end{tabular}
\end{table}

Within each cohort, the matched controls inherit the treated game's entry date
as a reference date. For trophy $i$ of game $g$ in cohort $c$, the outcome is
the change $\Delta y_{igc}$ in its completion rate between the two snapshots,
on the level (pp) and proportional ($\Delta \ln$) scales, the latter for
trophies with positive rates at both snapshots. Because level-scale
interactions are vulnerable to floor effects, proportional specifications
carry the heterogeneity analysis. We estimate the stacked
difference-in-differences (DiD)
\[
\Delta y_{igc} = \beta\,\mathit{treated}_{g} + \alpha_c + \varepsilon_{igc},
\]
where cohort fixed effects $\alpha_c$ absorb shared cohort-level changes and
$\beta$ is how much more a treated game's completion changed over its entry
window than its matched controls' did; we call its estimate the
\emph{entry estimate}. A log coefficient of $-0.2102$
corresponds to a $-19\%$ change in a trophy's baseline rate ($e^{-0.2102}-1$).
Standard errors are clustered by game ($285${} PlayStation clusters;
$44${} Xbox), the level at which treatment varies and controls repeat
across cohorts. As each trophy--game--cohort observation receives equal
weight, games with more observed trophies contribute more. We thus also
report estimates collapsed to one observation per game and cohort.

\subsection{Analysis Frames}
\label{sec:frames}
We estimate $\beta$ on two PlayStation frames. The primary frame
contains the $52${} cohorts whose treated game had no prior
exposure and whose matched controls have none either. It holds
$120${} games and 5,400 trophy units and answers RQ1. We
chose it as primary after the full-frame estimates were known
(Supplementary Section~S5). The full frame of all 131 identified
cohorts serves RQ2 to RQ4 for coverage and precision. As its estimates mix
first and later exposures, we repeat the RQ2 to RQ4 comparisons on the
primary frame in Section~\ref{sec:robust}. Because the excluded cohorts are
mostly June~2022 bulk-relaunch games, the primary frame is weighted toward
monthly additions (20 bulk-relaunch cohorts and 32 monthly additions,
against 86 and 45 in the full frame). Of the four earlier programs, the
PS~Plus Collection and Play at Home flag one control and one treated game
that the other two do not.
Table~\ref{tab:robust} reports the primary frame without these two programs
and every intermediate exclusion. Table~S1 lists the analysis samples.

\subsection{Trophy Labels and Multiple Testing}
\label{sec:labels}
For RQ4, we use the trophy flags that the TrueTrophies community assigns
(Main Storyline, Missable, Collectable, Online Mode, Players Required, and
others). The site defines a Main Storyline trophy as one guaranteed to unlock
during the primary playthrough and a Missable trophy as one whose every
opportunity to unlock can be bypassed \cite{truetrophies2026flags}. Under a
protocol committed before flag collection, we matched
12,352 trophies of 275 analytic games to these flags. The analyses use the
12,053 trophies on pages whose flagging the site marks as complete. The
story analyses use the Main Storyline flag, and the story-only rank orders
Main Storyline trophies by descending pre-entry platform rate within each
game--cohort. For comparisons between trophy types, each trophy counts once,
as multiplayer (Players Required, Online Skill, Community, or Viral, or Online
Mode together with Cooperative or Versus), skill (Difficulty Specific), grind
(Collectable, Cumulative, Level, Shop, or Time Consuming), missable
(Missable), or story (Main Storyline or Story Completed), in that order of
priority. Trophies with none of these flags drop out of the type comparisons.
Multiplayer share is the fraction of a game's matched trophies, Platinum
excluded, that are multiplayer under this rule, and unflagged trophies count
as the rest of the list.

Besides the community flags, a fixed keyword rule on trophy names and
descriptions gives a second multiplayer measure, and a language model
(Claude Sonnet~5) gives a third set of labels. To validate the labels, one
author, who had developed the codebook on a separate sample, coded a new
random sample of $200$ trophies and achievements without seeing any label
(hereafter the \emph{held-out coding}). No second coder took part, so every
agreement with the held-out coding below compares a label source with a single
coder. Against this coding, the flags agree
at $\kappa=.68$ for multiplayer versus the rest ($132$ matched trophies) and
$\kappa=.70$ across types ($86$ trophies with a mapped type). The keyword rule
agrees with the held-out coding at $\kappa=.78$ and with the flags at
$\kappa=.67$, and the language-model labels agree with the held-out coding at
$\kappa=.65$ across types and $\kappa=.92$ for multiplayer. Supplementary
Sections~S2 and~S4 describe the language-model procedure and repeat the
label-dependent analyses with its labels.

We adjust the exploratory RQ4 tests of whether the entry estimate differs by
a game or trophy characteristic (\emph{moderator} tests) for multiplicity with
Holm's step-down procedure within two families. The between-game family holds nine
interactions, for multiplayer-trophy share, completionist hours, and seven
genre indicators. The within-list family holds seven, for the most common
trophy, bottom-quartile rarity, story-only rank, multiplayer trophies against
the rest of the list, and missable, grind, and skill trophies against story
trophies. As we assembled the families after running their member tests,
the adjustment accounts for the number of tests but not for their selection
(Supplementary Section~S5).

\section{Results}

\subsection{Completion at First Exposure}
\label{sec:dilution}
\begin{figure}[t]
  \centering
  \includegraphics[width=\linewidth]{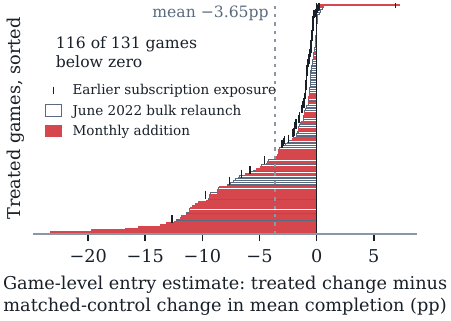}%
  \Description{Horizontal bar chart of 131
  treated PlayStation games sorted by their game-level entry estimate. 116 bars
  extend left of zero. Bars for June 2022 bulk-relaunch games are open slate
  and cluster within a few percentage points of zero; bars for monthly
  additions are filled red and form the long left tail reaching about minus
  23 percentage points. Short vertical ticks mark the 77 games with prior
  subscription exposure, most of which sit near zero. A dashed line marks the
  mean at minus 3.65.}
  \caption{Game-level entry estimates for the 131 identified PlayStation games
(full frame):
  the change in the mean platform rate of a game's trophies minus the mean change of its
  matched controls over the same window. Open slate bars are June~2022
  bulk-relaunch games; filled red bars are monthly additions; ticks mark
  games an earlier program had already reached; the dashed
  line marks the mean ($-3.65$pp, weighting games equally).}
  \label{fig:gamedid}
\end{figure}

Completion falls after a game's first subscription exposure (RQ1). In the
primary frame the stacked estimate is $-7.10$pp{} per trophy
($t=-13.5$), a proportional decline of $-35\%${}
(Table~\ref{tab:main}). Clustering by entry month as well as game, since
cohorts entering in the same month share that month's events (calendar
shocks), widens its 95\% interval from
$[-8.14,-6.07]${} to $[-9.24,-4.97]$. The difference-in-differences is negative
in 51 of 52{} cohorts, and the estimate survives collapsing to one
observation per game per cohort ($-7.44$pp{}). The treated mean
platform rate falls from $26.9\%$ to $19.7\%$ while controls move from $27.3\%$
to $27.1\%$. The treated decline is thus absolute and control rates do not
rise, the two facts the accounting condition needs. Over all 131 identified entries the
estimate is $-3.36$pp{} ($t=-10.8$; $-19\%${}), negative in 116 of 131 cohorts
(89\%{}), with full-frame controls drifting by $-0.11$pp. Two-way
clustering widens its interval to $[-5.45,-1.27]$. The gap between the frames
is itself a result, which Section~\ref{sec:shock} examines. The decline holds within each trophy grade, Bronze, Silver, Gold, and Platinum (all $p<.001$).
Figure~\ref{fig:gamedid} shows the game-level distribution. Games with prior
exposure cluster near zero (median $-0.5$pp against $-7.3$pp for the rest),
and the largest losses are monthly additions.

The Xbox analysis replicates the direction of the decline on a different
platform, metric, and rolling catalog, at lower precision. The estimate is
$-9.02$pp{} ($t=-3.0$; 95\% CI $[-14.98, -3.06]$, $p=.003$) from 257 achievement units in
24 cohorts and 44 games, and $-0.354$ on the log scale ($[-0.599,-0.109]$,
about $-30\%$). Collapsing to one observation per game and cohort gives
$-9.14$pp ($p=.003$). As the Xbox
sample excludes earlier EA~Play access, its fair comparison is the
PlayStation primary estimate of $-7.10$pp{} ($-0.425${} on the log
scale). Excluding the two treated games that Games with Gold had offered
earlier, and the cohorts with such a control, strengthens the Xbox estimate
(Table~\ref{tab:robust}). The wide Xbox interval contains the PlayStation
value.

The change is large enough to alter the rarity category that a platform
displays, such as Sony's four categories from Ultra Rare to Common, with
boundaries at $5\%$, $15\%$, and $50\%$ \cite{sony2018trophyrarity}. In the
primary frame,
$30.5\%$ of treated trophies moved to a rarer category after entry against $1.3\%$
of control trophies (matched difference $28.8$ points, $[24.2,33.3]$), and $15.2\%$
against $1.6\%$ over all 131 entries. On Xbox, $16.9\%$ of treated
achievements fell below the $11\%$ Rare threshold
\cite{microsoft2025raritycategory} against $2.4\%$ of controls (matched difference
$13.4$ points, $[3.9,22.8]$).
\begin{table*}
\caption{PlayStation~Plus: stacked difference-in-differences (DiD) estimates associated with catalog
entry for per-trophy completion. The primary frame (first exposure) keeps
cohorts whose treated game had never reached players through the
monthly games, PS~Now, the PS~Plus Collection, or Play at Home and whose
controls carry no such title match;
the full frame restores the 77 cohorts with prior exposure and the
22 controls with a prior-program title match (which returns two further cohorts). Cohort
fixed effects; SEs clustered by game
(120 clusters in the primary frame, 285 in the full frame). $^{***}p<.001$.}
\label{tab:main}
\Description{Each group of three rows gives a level estimate, a log change, and a
game-level estimate. The estimated decline is 7.103 percentage points in the
first-exposure sample and 3.359 points in the full sample. All six estimates
and their 95 percent confidence intervals are below zero.}
\centering
\begin{tabular}{lrrcr}
\toprule
Specification & Treated coef. & SE & $95\%$ CI & $n$ \\
\midrule
Primary frame (first exposure; 52 cohorts): level (pp) & $-7.103^{***}$ & 0.527 & $[-8.14, -6.07]$ & 5,400 \\
Primary frame (first exposure; 52 cohorts): proportional ($\Delta \ln$) & $-0.425^{***}$ & 0.034 & $[-0.49, -0.36]$ & 5,389 \\
Primary frame (first exposure; 52 cohorts): game-collapsed (pp) & $-7.442^{***}$ & 0.649 & $[-8.71, -6.17]$ & 132 \\
Full frame (all entries; 131 cohorts): level (pp) & $-3.359^{***}$ & 0.310 & $[-3.97, -2.75]$ & 15,516 \\
Full frame (all entries; 131 cohorts): proportional ($\Delta \ln$) & $-0.210^{***}$ & 0.020 & $[-0.25, -0.17]$ & 15,502 \\
Full frame (all entries; 131 cohorts): game-collapsed (pp) & $-3.636^{***}$ & 0.393 & $[-4.41, -2.87]$ & 350 \\
\bottomrule
\end{tabular}
\end{table*}

\subsection{Early Decline and Post-Exit Persistence}
\label{sec:shock}
\begin{table*}
\caption{Timing of the PlayStation decline. Level estimates are in percentage
points; the row for games captured again is on the log scale. Full frame
unless the row says otherwise. Cohort fixed effects; SEs clustered by game.}
\label{tab:timing}
\Description{Rows group comparisons by the timing of the archived captures. At 30 to 90
days after entry, the estimated difference is minus 5.49 percentage points
across 21 cohorts. In 44 cohorts observed after exit, the estimated further
change is minus 0.04 percentage points, with a 95 percent confidence interval
from minus 0.22 to plus 0.15.}
\small
\centering
\begin{tabular}{lrl}
\toprule
Comparison & Cohorts & Estimate [95\% CI] \\
\midrule
Post-entry snapshot 30--90 days after entry & 21 & $-5.49$ $[-7.24,-3.74]$ \\
\quad cohorts meeting the primary frame's conditions & 9 & $-8.28$ $[-10.91,-5.64]$ \\
\addlinespace[\aboverulesep]
Post-entry snapshot within 120 days & 38 & $-4.01$ $[-5.25,-2.76]$ \\
\quad 121--240 days & 38 & $-3.83$ $[-4.90,-2.77]$ \\
\quad 241--400 days & 55 & $-2.61$ $[-3.45,-1.77]$ \\
\addlinespace[\aboverulesep]
Further change between two in-catalog captures & 19 & $-0.101$ $[-0.168,-0.034]$ \\
\quad (median 959 days apart; log scale) & & \\
\addlinespace[\aboverulesep]
Further change after exit, treated minus control & 44 & $-0.04$ $[-0.22,+0.15]$ \\
\quad (median 449 days after exit) & & \\
\quad cohorts meeting the primary frame's conditions & 11 & $+0.10$ $[-0.32,+0.52]$ \\
\bottomrule
\end{tabular}
\end{table*}
The decline appears rapidly after entry (RQ2; Table~\ref{tab:timing}).
Restricted to trophies with a post-entry snapshot 30 to 90 days after entry,
the full-frame estimate is $-5.49$pp{}, and the cohorts meeting the primary
frame's conditions give $-8.28$pp, close to the primary frame's full-window
estimate for monthly additions ($-8.61$pp, reported later in this section).
The estimate is largest within 120 days of entry and smallest at 241 to 400
days, and the decline is spread more evenly across a game's list at later
captures (Supplementary Section~S7).

A smaller decline at later horizons could mean that entrants catch up, but
these horizons compare different games, archived early or late. We therefore
also track the same games over time. Nineteen treated games were captured again
while still in the catalog, alongside matched controls captured within $60$
days of both dates. Between the two captures, treated trophies fell further
relative to controls, and rare trophies fell more than common ones (treated $\times$ log rank by pre-entry
platform rate $-0.055$, $p=.016$). The gap was wider at the second capture, a median of
959 days later. Continued subscriber inflow could produce this
widening even while earlier entrants keep earning (Supplementary
Section~S7).

\begin{figure}
  \centering
  \includegraphics[width=\linewidth]{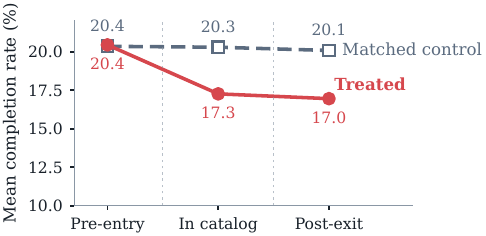}%
  \Description{Line chart with three x positions: pre-entry, in catalog, and
  post-exit. The control line stays near 20.4 to 20.1 percent. The treated
  line falls from 20.4 to 17.3 at entry and reaches 17.0 after exit.}
  \caption{Completion across three regimes for games later removed from the
  catalog (PlayStation~Plus); treated is the solid red line with filled
  circles, control the dashed slate line with open squares. Both series use the same $44$ matched cohorts (32 had prior
exposure, and 11 meet the primary frame's conditions). The treated mean remains below its pre-entry
  level after exit. The vertical axis starts at $10\%$.}
  \label{fig:regimes}
\end{figure}

Completion also remains below its pre-entry level after a game leaves the
catalog. Exit alone does not reverse dilution because a rate can recover only
through new earning by incumbents or entrants, deletion of zero-trophy
records, or later arrivals with above-average attainment. An on--off design
tracks pre-entry, in-catalog, and post-exit rates for the $44$ PlayStation
cohorts ($98$ games, 4,919 trophy units) with all three regimes observed
for both the treated game and its controls (Figure~\ref{fig:regimes}).
Treated means fall from $20.4\%$ to $17.3\%$ in the catalog and stay at
$17.0\%$ after exit, while control means stay near $20\%$. The exit DiD, the treated-minus-control change from the in-catalog to the
post-exit capture, is close to zero in all 44 cohorts and in the 11 that meet
the primary frame's conditions (Table~\ref{tab:timing}). No post-exit recovery is detected, though the intervals allow a
small rebound. Because no matched Xbox cohort has both an in-catalog and a
post-exit capture, the persistence claim rests on PlayStation alone.

Prior exposure points the same way. If an earlier program had already diluted
a game's rates and that dilution persisted, a later Extra entry should add
little, and cohorts with prior exposure indeed decline little. Of the 131
cohorts, 77 had prior exposure, 34 through the monthly-game program, 64
through PS~Now, and 11 through the PS~Plus Collection or a Play at Home
giveaway, 10 of these 11 also through another program. Their entry estimate is $-0.90$pp
($[-1.30,-0.49]$; $-0.08$ on the log scale), against $-7.09$pp{} for the
54 cohorts without prior exposure before exposed controls are dropped. This
prior-exposure gap largely explains why estimates vary by entry route. In the
full frame, June~2022 bulk-relaunch games show $-1.9$pp versus $-6.5$pp for
subsequent monthly additions (interaction $+4.55$, $t=+6.2$), and 65 of the
86 bulk-relaunch cohorts had prior exposure, compared with only 12 of the 45
monthly additions. In a joint model, prior exposure accounts for more than
half of this gap, with a prior-exposure interaction of $+5.3$pp and a route
interaction of $+1.9$pp. Inside the primary frame, bulk-relaunch games give
$-4.98$pp ($[-6.19,-3.77]$; 20 cohorts) and monthly additions $-8.61$pp
($[-9.99,-7.22]$; 32 cohorts). Reweighting these to the full frame's route
mix gives $-6.2$pp. The primary frame's composition thus accounts for under a
quarter of its distance from $-3.36$pp{}, and the rest coincides with the
prior-exposure exclusions. Monthly additions also show greater
tracked-audience growth (median $+84\%$ at entry, against $+21\%$ for
bulk-relaunch games).

\subsection{Audience Expansion and Tracker Populations}
\label{sec:who}
Under the accounting condition, the drop comes from entrants with
below-average attainment. RQ3 examines two observable properties of that
inflow, whether it coincides with catalog entry and where entrants sit
relative to achievement-focused tracker populations. In the full frame, the
tracked audience for a game jumps a median $+28.3\%${} around entry against
$+13.6\%${} for matched controls (on Xbox, $+180\%${} against
$+65\%${}), about twice on PlayStation and three times on Xbox. While the
influx is timed to entry and exceeds controls' organic growth, concurrent
promotions or patches could also draw players. The timing therefore does not
show that the catalog alone drew them. Among the $131$ treated PlayStation
games with tracked-audience measurements, larger influxes accompany larger
declines in mean platform rate, $-5.44$pp per unit of log growth
(heteroskedasticity-robust 95\% CI $[-7.40,-3.48]$).

Tracked-audience growth does not measure how much the plat\-form-wide
population grew, but the accounting condition bounds that growth from below.
If no account earned a given trophy over the window,
the ratio of its pre- to post-entry rate would equal the growth of the
represented population. Any account that earns it lowers the
ratio, which is therefore a lower bound on that growth. The bound uses the
treated games' own rates and needs no assumption about the controls. Because
Sony rounds rates to $0.1$pp, we take each rate at the end of its rounding
interval that minimizes the ratio. The trophy-weighted geometric mean of the
treated games' growth is then at least $13\%${} in the full frame
and $46\%${} in the primary frame, and the largest bound among each
game's trophies has a median of $+15\%${} (IQR $[+4\%, +70\%]${}; Supplementary
Section~S7).

\begin{figure}
  \centering
  \includegraphics[width=\linewidth]{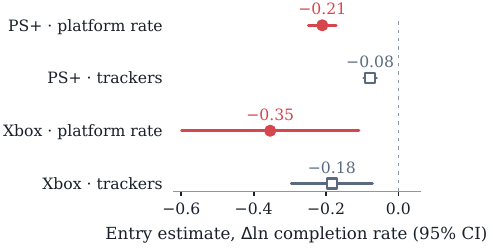}%
  \Description{Forest plot of four log-change estimates with 95\% confidence
  intervals. Platform estimates are about minus 0.21 on PlayStation and
  minus 0.35 on Xbox; tracker estimates are about minus 0.08 and minus 0.18.
  Tracker point estimates are less negative than platform
  estimates on both platforms; the Xbox intervals are wider.}
  \caption{Platform-rate and tracker-rate estimates
  (PlayStation: full frame, 131 cohorts; inside the primary frame the
tracker gap is $+0.27$, Section~\ref{sec:robust}). The
population contrast indicates smaller tracker declines on both platforms, with wider
  intervals on Xbox.
  Filled red circles show platform-wide estimates; open slate squares show
  tracker estimates.}
  \label{fig:gradient}
\end{figure}

The decline is smaller in achievement-focused tracker populations
(Figure~\ref{fig:gradient}). Measured with the tracker rate instead of the
platform rate, the proportional estimate shrinks from $-19\%${} to
$-8\%${} on PlayStation and from $-30\%${} to $-17\%${} on
Xbox. Regressing each unit's tracker-minus-platform log change on treatment
with cohort fixed effects gives a positive gap of $+0.132${} on
PlayStation (95\% CI $[+0.107, +0.158]${}, $p<.001${}) and $+0.170${}
on Xbox (95\% CI $[+0.007, +0.334]${}, $p=.041${}). The tracker-only
estimates remain negative on both platforms (both $p<.01$). If
tracked profiles are not removed and entry does not prompt existing profiles
to refresh, the accounting condition can also characterize tracker entrants
(Supplementary Section~S7 gives an illustrative calculation). The smaller
tracker decline thus does not mean that catalog entrants are absent from
tracker populations. It is consistent with tracker entrants arriving closer
to incumbents' attainment, but a smaller entrant share within the tracker
population or greater continued earning by tracked incumbents would produce
the same gap, and aggregate rates cannot separate them.

\subsection{The Anatomy of Dilution Within Games}
\label{sec:anatomy}
\begin{figure}
  \centering
  \includegraphics[width=\linewidth]{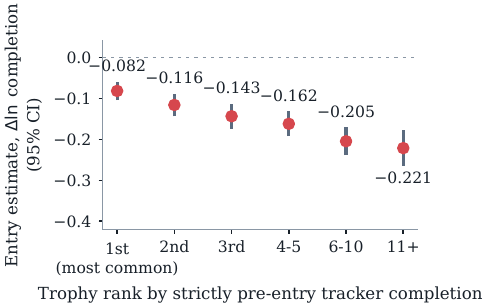}%
  \Description{Coefficient plot. The estimated proportional decline grows
  from minus 0.082 for the most commonly earned trophy to minus 0.221 for trophies
  ranked eleventh or later by descending pre-entry completion rate. Each
  point estimate is more negative than the one before it, with the steepest
  per-rank decline at the top. All confidence
  intervals remain below zero.}
  \caption{Observed matched entry estimates by within-game completion-rate rank
  (PlayStation~Plus, full frame, 131 cohorts). Trophies are ranked from
  highest to lowest strictly pre-entry tracker rate, a proxy for how
  commonly a trophy is earned; points are proportional estimates and bars are 95\%
confidence intervals clustered by game. Inside the primary frame the bins run
from $-0.155$ to $-0.457$ (Supplementary Section~S7).}

  \label{fig:profile}
\end{figure}

RQ4 asks how the loss is distributed across a trophy list. We order each
game's trophies by their pre-entry tracker rates, which show how commonly a
trophy is earned. The ranking measures neither difficulty nor progression
order. The point estimates deepen across each successive rank bin, steeply over the first
three ranks and much more gradually below them. The matched log-rate estimate is
$-0.082${} for the most commonly earned trophy, $-0.116$, $-0.143$,
$-0.162$, and $-0.205$ for ranks two, three, four to five, and six to ten,
and $-0.221${} beyond rank ten (Figure~\ref{fig:profile}). With game fixed
effects, which compare trophies sharing the same platform denominator, the
most commonly earned trophy declines less than the rest of its list, a
difference of $+0.141$ ($t=+6.7$){} that survives the seven-test within-list
correction (Holm-adjusted $p<.001$; specified post hoc, Supplementary
Section~S5), and holds when ranking on the platform baseline. On
platform-rate ranks, the top three together decline by $0.10$ less than the
rest (95\% CI $[+0.07,+0.14]$), whereas ranks eleven and deeper differ from
ranks four to ten by only $-0.029$ ($[-0.063,+0.005]$). Because Sony publishes
rates at $0.1$pp resolution, we repeat the profile on trophies with
pre-entry rates of at least $5\%$. The first three bins are unchanged and
the deepest moves to $-0.26$, so rounding does not create the shape.

Coarser operationalizations miss this pattern because of its shape. The
interaction of treatment with within-game rarity
(bottom-quartile pre-entry rate) is not statistically significant on either platform
($-0.02${} and $+0.01${}, n.s.), because the split
pools the steep top three ranks with the middle of the list. A linear
percentile-rank interaction is likewise the wrong shape ($-0.09$,
$[-0.21,+0.02]$). Nor is the deep end of the profile an artifact of
downloadable content. Excluding its trophies leaves the deepest bin no
shallower (Supplementary Section~S7).

\begin{table*}
\caption{Change in the entry estimate along the list order of the main story.
Each row reports the treated $\times$ list-position interaction on the log
scale among trophies flagged Main Storyline, in game--cohorts with at least
four of them (1,647 trophy units, 59 cohorts). List position runs from 0 (the
first story trophy in the list) to 1 (the last), and a negative value means a
larger decline later in the story. Row 1 is the test fixed in our protocol
before flag collection; rows 3--5 build on row 2 and are post hoc.
SEs clustered by game.}
\label{tab:story}
\Description{Five models compare how the entry estimate varies with a story trophy's
position in the list. All five estimates are negative. The 95 percent
confidence intervals include zero for the first four models. Only the model
adjusting for the pre-entry rate has an interval entirely below zero, from
minus 0.225 to minus 0.040.}
\small
\centering
\begin{tabular}{l>{\raggedright\arraybackslash}p{0.41\linewidth}l}
\toprule
Model & What it does & Estimate [95\% CI] \\
\midrule
1. Treated gradient only & Estimates a list-order gradient for treated trophies and assumes control trophies have none & $-0.077$ $[-0.175,+0.021]$, $p=.13$ \\
2. Treated and control gradients & Adds a list-order gradient for control trophies & $-0.090$ $[-0.190,+0.009]$, $p=.075$ \\
3. Within-game comparison & Compares trophies of the same game (game fixed effects) & $-0.086$ $[-0.187,+0.015]$, $p=.096$ \\
4. Adjusted for within-story rank & Holds fixed how commonly each story trophy was earned, by rank & $-0.030$ $[-0.102,+0.042]$, $p=.42$ \\
5. Adjusted for pre-entry rate & Holds fixed the trophy's log pre-entry rate relative to its game & $-0.132$ $[-0.225,-0.040]$, $p=.005$ \\
\bottomrule
\end{tabular}
\end{table*}
Trophies flagged as Main Storyline let us ask whether dilution deepens along
the story, as it would if entrants stopped partway. List order approximates
story progression without recording it. Table~\ref{tab:story} reports
the list-order test fixed in our protocol before flag collection (outside the
Holm families) and four variants. Every estimate is negative, but only
one post hoc variant, which holds each trophy's log pre-entry rate fixed, is
statistically significant ($-0.132$, $p=.005$). Holding within-story rank
fixed instead brings the estimate close to zero. Ordering story trophies by
how commonly they were earned, rather than by list position, gives a similar
linear interaction ($-0.105$, $[-0.220,+0.009]$, Holm-adjusted $p=.36$;
2,419 trophy units). Within the main story, list
order and platform-rate rank correlate at $\rho=.72$, which leaves narrative
position and how commonly a trophy was earned hard to separate. The data thus
suggest, but do not establish, that entrants drop off along the story.

Trophy types add little structure within a game. Compared with story
trophies of the same game, grind trophies decline slightly more ($-0.047$ log
points, Holm-adjusted $p=.003$), while missable and skill trophies show no
detectable difference ($-0.035$ and $-0.023$). The grind difference is small
next to the average decline of $-0.21$, and with the language-model labels it
is not Holm-significant ($p=.11$; Supplementary Section~S4). Multiplayer
trophies show no detectable difference from the rest of their list
($+0.005$, $p=.82$). Pooled cross-game estimates differ more, from $-39\%$ for
missable trophies (381 units in 54 games) to $-7\%$ for multiplayer trophies
(28 games), but they compare different sets of games (Supplementary
Section~S7) and thus mainly reflect which games carry each type.

The rank profile answers the last question left open by the accounting
condition, how entrants' aggregate attainment is distributed across trophies.
Entrants who earned nothing would lower every trophy's rate by the same
factor, adding to every denominator and no numerator. The profile rejects that
rank-invariant shift unless incumbents' own earning changed with rank. If
incumbents' earning did not vary with rank, entrants' relative aggregate
attainment is highest for the most commonly earned trophies and falls steeply
beyond them. Commonly earned main-story trophies tend to
come earlier, but many rare trophies are optional or cumulative. The profile
therefore invites three readings. Entrants may have stopped early, skipped
optional content, or had too little time with the game by the post snapshot.
Supplementary Section~S7 translates the profile into entrants' attainment
relative to incumbents under explicit anchoring assumptions.

\subsection{Unequal Dilution Across Games}
\label{sec:exposure}
\begin{table*}
\caption{Between-game moderators of the entry estimate in the PlayStation full
frame (log scale). Each row interacts treatment with a game-level moderator,
with its main effect and cohort fixed effects. Rows for treated games only
regress each treated game's mean log change on the moderator, with log
tracked-audience growth where the row says adjusted. Holm-adjusted $p$ values are over the nine
between-game tests.}
\label{tab:moderators}
\Description{Rows report game counts and coefficients for multiplayer share, genre, and
completion time. The coefficient for community-coded multiplayer share is
positive at 0.34. After excluding six multiplayer-heavy treated games, the
estimate is 0.36 with a 95 percent confidence interval spanning zero. Shooter
and log completionist hours have positive coefficients, while indie has a
negative coefficient.}
\small
\centering
\begin{tabular}{lrl}
\toprule
Moderator & Games & Coefficient \\
\midrule
Multiplayer share (community flags) & 271 & $+0.34$ ($t=+5.9$; Holm $p<.001$) \\
\quad without the six multiplayer-heavy treated games & 265 & $+0.36$ $[-0.43,+1.15]$ \\
\quad treated games only, unadjusted & 128 treated & $+0.21$ ($t=+1.5$) \\
\quad treated games only, adjusted for audience growth & 128 treated & $+0.08$ ($t=+0.8$) \\
Multiplayer share (keyword rule) & 130 & $+1.61$ $[+1.01,+2.20]$ \\
\quad same games, language-model labels & 130 & $+1.10$ $[+0.72,+1.48]$ \\
\addlinespace[\aboverulesep]
Shooter & 285 (61 shooter) & $+0.14$ (Holm $p=.001$) \\
Indie & 285 (69 indie) & $-0.17$ (Holm $p=.008$) \\
\addlinespace[\aboverulesep]
Log completionist hours & 262 & $+0.091$ ($t=+5.2$){} (Holm $p<.001$) \\
\quad without the shortest tercile (under 22 hours) & 177 & $+0.11$ ($t=+5.5$) \\
\quad treated games only, unadjusted & 129 treated & $+0.068$ ($t=+2.9$) \\
\quad treated games only, adjusted for audience growth & 129 treated & $+0.037$ ($t=+2.4$) \\
\bottomrule
\end{tabular}
\end{table*}
The second half of RQ4 asks how dilution varies across games in the full
frame (Table~\ref{tab:moderators}). First, dilution is smaller in games with a
higher share of multiplayer trophies. Six treated games with more than a fifth
of their list in multiplayer trophies supply most of the variation.
Multiplayer share shows no detectable association with tracked-audience growth
($t=-1.2$), yet among treated games, adjusting for that growth shrinks the
coefficient from $+0.21$ to $+0.08$. The keyword rule and the language-model
labels give larger positive coefficients on the 130 games with collected
trophy descriptions, with the same reliance on a few multiplayer-heavy games.

Second, across games with completion-time data \cite{howlongtobeat2026},
shorter games exhibit greater dilution, and the relationship is not confined
to the shortest games. It holds after dropping the shortest tercile, at the
game level, and when any single treated title is left out. Once
tracked-audience growth enters the model, the length coefficient among treated
games halves, from $+0.068$ to $+0.037$, but remains detectable, with audience
growth at $t=-13.2$.

Third, of the seven genre indicators, two survive the Holm correction. Shooter
games (61) decline less and indie games (69) more. The other five genre
contrasts are not Holm-significant.

\begin{table*}
\caption{Alternative explanations and sensitivity checks for the entry
estimate. Level estimates are in percentage points and proportional
estimates in $\Delta\ln$; brackets give $95\%$ confidence intervals with
game-clustered standard errors, except the entry-month rows, which cluster
by game and entry month. In the first block, the two rows after the primary
frame repeat it under narrower prior-exposure lists. The Game~Pass rows are
the Xbox replication (24 cohorts, 257 observations), and the Games with Gold rows remove games with an earlier spell in
Xbox's monthly program. $^{\dagger}$Cohort counts vary with window
eligibility. Supplementary Section~S7 describes the checks.}
\label{tab:robust}
\Description{Four blocks compare PlayStation exposure definitions, full-sample checks,
first-exposure checks, and Xbox specifications. PlayStation estimates show
declines of 0.90 percentage points for previously exposed titles and 7.10
points in the first-exposure sample. The Xbox headline decline is 9.02 points.
With a tighter capture window the estimate is minus 6.31 points and its 95
percent confidence interval includes zero.}
\footnotesize
\centering
\begin{tabular}{lrrr}
\toprule
Specification & Cohorts & Level (pp) & Proportional \\
\midrule
\emph{PlayStation~Plus: from the full frame to the primary frame} & & & \\
Full frame (all identified entries; Table~\ref{tab:main}) & 131 & $-3.36$ $[-3.97,-2.75]$ & $-0.21$ $[-0.25,-0.17]$ \\
Excluding only titles with earlier PlayStation~Plus monthly-game history & 97 & $-4.48$ $[-5.20,-3.77]$ & $-0.28$ \\
Excluding only titles with PS~Now history & 67 & $-5.57$ $[-6.58,-4.56]$ & $-0.32$ \\
Excluding prior-exposure titles, controls kept & 54 & $-7.09$ $[-8.05,-6.12]$ & $-0.41$ \\
Primary frame (first exposure; Table~\ref{tab:main}) & 52 & $-7.10$ $[-8.14,-6.07]$ & $-0.43$ $[-0.49,-0.36]$ \\
\quad adjusted for release year, audience, and tracker completion & 51 & $-6.06$ $[-7.15,-4.96]$ & $-0.37$ \\
\addlinespace[\aboverulesep]
Without PS~Plus Collection and Play at Home flags & 53 & $-6.93$ $[-7.96,-5.89]$ & $-0.41$ \\
\quad and with 2020--2022 PS~Now sources only & 55 & $-6.73$ $[-7.72,-5.74]$ & $-0.40$ \\
\addlinespace[\aboverulesep]
Prior-exposure titles only & 77 & $-0.90$ $[-1.30,-0.49]$ & $-0.08$ \\
All entries, 22 prior-program controls excluded & 123 & $-3.51$ $[-4.14,-2.88]$ & $-0.23$ \\
\midrule
\emph{PlayStation~Plus: checks on the full frame} & & & \\
Excluding entry within 12 months of release & 125 & $-3.14$ $[-3.74,-2.54]$ & --- \\
Adjusted for release year, audience, and tracker completion & 130 & $-2.81$ $[-3.38,-2.24]$ & $-0.18$ \\
\addlinespace[\aboverulesep]
Pre-entry placebo (fake entry date) & 83 & $-0.17$ $[-0.33,-0.02]$ & $-0.02$ \\
Excluding controls within a year of list start at the pre snapshot & 120 & $-2.97$ $[-3.58,-2.36]$ & --- \\
Excluding treated games within a year of list start at the pre snapshot & 111 & $-2.42$ $[-2.98,-1.85]$ & --- \\
\addlinespace[\aboverulesep]
Standard errors clustered by game and entry month & 131 & $-3.36$ $[-5.45,-1.27]$ & --- \\
Excluding entries in June 2022 & 45 & $-6.46$ $[-8.58,-4.35]$ & --- \\
Excluding entries in May--July 2022 & 43 & $-6.55$ $[-8.74,-4.37]$ & --- \\
\addlinespace[\aboverulesep]
Later catalog entrants as controls & 112 & $-2.11$ $[-2.79,-1.44]$ & $-0.15$ \\
\addlinespace[\aboverulesep]
Reweighted to the 341 matched games with a pre-entry capture & 131 & $-3.62$ $[-4.43,-2.82]$ & --- \\
\addlinespace[\aboverulesep]
Excluding titles with multiple platform/region variants & 109 & $-3.33$ $[-4.00,-2.67]$ & --- \\
Single-variant current-list titles only & 61 & $-4.23$ $[-5.18,-3.28]$ & --- \\
Removed-title (month-level) histories only & 48 & $-2.26$ $[-3.10,-1.41]$ & --- \\
Bulk cohorts reassigned to each regional rollout date & 127--140$^{\dagger}$ & $-3.02$ to $-3.47$ & --- \\
Pre- and post-entry gap lengths as covariates & 131 & $-3.47$ $[-4.11,-2.83]$ & --- \\
Post snapshot required by day 210 & 60 & $-4.56$ $[-5.56,-3.56]$ & --- \\
Both endpoints within 30\,d of the modal date pair & 20 & $-5.56$ $[-7.64,-3.48]$ & $-0.31$ $[-0.44,-0.19]$ \\
Excluding PS5-labeled trophy pages & 101 & $-1.95$ $[-2.38,-1.52]$ & $-0.13$ \\
PS5-labeled trophy pages only & 30 & $-8.25$ $[-9.93,-6.56]$ & $-0.48$ \\
\addlinespace[\aboverulesep]
Bottom-quartile interaction (shape check) & 131 & --- & $-0.02${} \\
\midrule
\emph{PlayStation~Plus: checks inside the primary frame} & & & \\
Bulk-relaunch cohorts only & 20 & $-4.98$ $[-6.19,-3.77]$ & $-0.33$ \\
Monthly additions only & 32 & $-8.61$ $[-9.99,-7.22]$ & $-0.50$ \\
\addlinespace[\aboverulesep]
Pre-entry placebo (fake entry date) & 19 & $+0.02$ $[-0.21,+0.26]$ & $-0.03$ \\
Excluding controls within a year of list start at the pre snapshot & 46 & $-6.81$ $[-7.96,-5.66]$ & --- \\
Excluding treated games within a year of list start at the pre snapshot & 34 & $-5.89$ $[-7.12,-4.66]$ & --- \\
\addlinespace[\aboverulesep]
Standard errors clustered by game and entry month & 52 & $-7.10$ $[-9.24,-4.97]$ & --- \\
Excluding entries in June 2022 & 32 & $-8.61$ $[-10.62,-6.59]$ & --- \\
Excluding entries in May--July 2022 & 31 & $-8.61$ $[-10.66,-6.55]$ & --- \\
\addlinespace[\aboverulesep]
Later catalog entrants as controls & 39 & $-5.48$ $[-6.66,-4.29]$ & $-0.37$ \\
\midrule
\emph{Game~Pass} & & & \\
Headline: pre $\le 500$\,d, last post in $[30,400]$\,d & 24 & $-9.02$ $[-14.98,-3.06]$ & $-0.35$ $[-0.60,-0.11]$ \\
Tight: pre $\le 365$\,d, post in $[30,300]$\,d & 20 & $-6.31$ $[-13.28,+0.66]$ & $-0.22$ $[-0.50,+0.06]$ \\
Wide: pre $\le 800$\,d, post in $[30,600]$\,d & 25 & $-8.97$ $[-14.73,-3.22]$ & $-0.36$ $[-0.59,-0.12]$ \\
\addlinespace[\aboverulesep]
Game level, matching covariates added & 24 & $-8.93$ $[-15.81,-2.04]$ & --- \\
Observations after the treated game's exit dropped & 24 & $-7.06$ $[-13.09,-1.04]$ & --- \\
Excluding Xbox Play Anywhere titles & 23 & $-9.33$ $[-15.47,-3.18]$ & --- \\
\addlinespace[\aboverulesep]
Excluding the two treated games with a Games with Gold spell & 22 & $-9.51$ $[-15.78,-3.24]$ & $-0.37$ $[-0.63,-0.11]$ \\
Also excluding cohorts whose control had a Games with Gold spell & 19 & $-9.96$ $[-17.41,-2.52]$ & $-0.35$ $[-0.66,-0.05]$ \\
\addlinespace[\aboverulesep]
Bottom-quartile interaction (shape check) & 24 & --- & $+0.01${} \\
\bottomrule
\end{tabular}
\end{table*}

\subsection{Alternative Explanations}
\label{sec:robust}
We examine five alternative explanations for the estimated decline, and
none of them accounts for it. Every re-estimate of the entry decline below stays
negative, and only the tight Xbox window has an interval that includes zero.
Treated games and controls diverge little before entry, although the
full-frame divergence is not zero.
Table~\ref{tab:robust} reports the corresponding checks.

\paragraph{Launch dynamics}
Shortly after release, a game's completion rates change on their own, as the
first buyers, who tend to play intensively, give way to a broader audience.
A catalog entry soon after release would mix these launch dynamics with the
entry itself. Games, however, enter a median $49$ months after release, and
excluding entries within a year of release leaves the full-frame estimate at
$-3.1$pp.

\paragraph{Divergence before entry}
A placebo that treats the pre-entry snapshot as a fake post-entry
observation tests whether treated games and controls diverged before entry.
Over windows that open at least 180 days after a trophy list's start, since
new pages show near-zero rates that then climb, it gives $-0.17$pp (95\% CI
$[-0.33,-0.02]$) over 83 full-frame cohorts and $+0.02$pp
($[-0.21,+0.26]$) over 19 primary-frame cohorts. The full-frame divergence is
about a ninth of the entry estimate on the same cohorts ($-1.51$pp), and the
primary-frame interval includes zero. Dropping games whose trophy list was
under a year old at the pre-entry snapshot leaves the full-frame estimate at
$-2.97$pp (controls) and $-2.42$pp (treated games).

\paragraph{Calendar shocks}
Events in the month of entry, such as a platform-wide sale or the
publicity around a catalog relaunch, could drive the estimate if they
affect treated games more than controls, and 86 of the 131 cohorts
entered in the June~2022 relaunch. Dropping that month strengthens the
estimate to $-6.46$pp ($-8.61$pp in the primary frame), and dropping any
single entry month leaves it between $-6.46$ and $-3.24$pp.

\paragraph{Control comparability}
Games chosen for the catalog may differ from never-catalog games in ways
that matching misses. Using games that enter the catalog more than 430 days
later as controls gives $-2.11$pp over 112 cohorts, close to the $-2.66$pp
that never-catalog controls give on the same cohorts, although only 12 later
entrants qualify and one of them serves all 112 cohorts. The accounting
condition also requires that control rates do not rise, and fixed sets of
control trophies followed over two to four years after release show no rise.

\paragraph{Selection into the archive}
Inclusion requires a post-entry capture, which attention drawn by entry
could make more likely. Among the 341 matched games with a pre-entry capture,
retained games enter later and have pre snapshots closer to entry.
Reweighting the 131 cohorts to these 341 games by their inverse probability
of reaching the analytic sample gives $-3.62$pp{} (95\% CI
$[-4.43,-2.82]$), against $-3.36$pp{} unweighted.

\paragraph{Sensitivity checks}
Checks of title mapping, catalog dates, and gap lengths leave the
PlayStation full-frame estimate between $-2.3$ and $-4.2$pp. Stricter snapshot
timing keeps fewer cohorts and gives larger estimates ($-4.56$ and
$-5.56$pp), and PS5-labeled pages decline more than the rest ($-8.25$ against
$-1.95$pp). The Xbox estimate stays negative across observation windows
(Table~\ref{tab:robust}; Supplementary Section~S7).

\paragraph{Primary-frame replication}
The RQ2 to RQ4 comparisons also hold inside the primary frame.
The most commonly earned trophy declines $0.27$ (SE $0.04$) less than the
rest of its list, the tracker gap is $+0.27$ (SE $0.02$), and the
multiplayer-share, length, and indie interactions are $+1.97$, $+0.14$, and
$-0.25$ (all $p\le.001$; the multiplayer coefficient rests on the few treated
games with any multiplayer trophies), and the shooter interaction keeps its sign
($+0.18$, $p=.066$). The between-game moderators are therefore not proxies for
prior exposure.

\section{Discussion}
The four research questions show why the represented population and a game's
distribution history matter for reading a completion rate. We take up what
that means for HCI measurement, for interpreting play, and for design.

\subsection{Metric Validity as an HCI Contribution}
\label{sec:validity}
Games research in HCI runs on behavioral traces, and completion
metrics are widely used among them. They ground studies of difficulty and player
experience and anchor claims about who plays and how
\cite{kwak2022trophy,bailey2019completion,apperley2019evaluating}. Our
findings challenge their use as stable proxies for engagement, difficulty, or persistence
when the represented populations change.

Each proxy use is affected in a different way. For engagement, a broadened audience makes a game
look under-finished by Bailey and Miyata's measure even if its paying players
finished it \cite{bailey2019completion}. For difficulty, nearly a third of trophies
moved to a rarer displayed category at first exposure with
unchanged requirements (Section~\ref{sec:dilution}). For persistence,
the decay down a list that prior work reads as a persistence dynamic
\cite{cunha2024complexity} is steeper after catalog entry. Because distribution events accumulate over a
title's life (77 of our 131 identified entries had an earlier one), part of a
cross-year trend such as those Kwak traces \cite{kwak2022trophy} may reflect distribution history. In each case the number
remains a valid description of its population, and what catalog history
contaminates is the comparison across games or across time. In the
archive-supported cohorts the shift in rates persists after exit and, like
the drift that undermined Google Flu Trends \cite{lazer2014parable}, it is
invisible in the metric itself.

The two games of the Introduction show this. The Order: 1886 held steady while
Children of Morta fell after its June~2022 entry, and only the distribution history tells them apart. The case sits at
the strong end of the distribution (the median game loses about $1.2$pp in the
full frame and about $7.3$pp among games without prior exposure), but the
ambiguity applies at any size. A reportable
completion rate therefore has three parts, none of which requires platform
cooperation. The first is the population it was computed over, stated as a
platform or a tracker population, since the two are different populations. The
second is its observation date, and the third is the game's distribution
history, which our month-level membership reconstructions supply for both
catalogs. For Children of Morta, in PlayStation~Plus Extra since June~2022,
such a report gives $21\%$ for the platform title population in 2025, against
$38.0\%$ before entry, and $35\%$ for the tracker population, against $51\%$
before entry.

The interpretation problem is not confined to research datasets. Platforms
show the rate to players as rarity \cite{sony2018trophyrarity,xbox2016rarity},
and achievements matter to players as markers of skill and status and as
motivators \cite{jakobsson2011achievement,cruz2017need,mayrhofer2026trophies}.
Players on TrueAchievements note that Game~Pass also inflates the site's own
rarity ratios, which it computes over its tracked users
\cite{trueachievements2022ratio}. Our datasets do not show how
widely players notice or whether the change affects motivation or identity.
They show that the displayed signal itself changes. An identical
accomplishment can appear rarer after a platform changes how a game is
distributed. Where players read rarity as feedback on competence
(Section~\ref{sec:rw-achievements}), that feedback changes while the
accomplishment does not. This is a platform-governance question adjacent to
work on feeds, moderation, and recommendation
\cite{nieborg2018platformization,chandrasekharan2017you}. For player research,
a display study could test whether showing an accomplishment against both the
platform and the tracker rate (Figure~\ref{fig:mockup}) changes how competent
players feel, and tracker usage around catalog entry could show whether trophy
hunters who use rarity as a status signal move to tracker rates.

\subsection{What the Rates Imply About Entrants}
Under the accounting condition, the decline implies an audience expansion. The data place it at catalog entry, and games with larger tracked-audience growth lose more. This pattern fits a zero-price account
of broader participation \cite{shampanier2007zero}, in which subscribers try
games they would not have bought. The rank profile of Section~\ref{sec:anatomy} fits three readings, and each has a partial
test. If entrants simply had too little time, the gap should narrow as they keep
playing, and the evidence points both ways. Across cohorts, the decline is
smaller when the post-entry snapshot comes later, but these comparisons
involve different games. Within the same games, captured again two and a half
years later, the gap widened rather than closed, although accounts
arriving in the meantime could hide catch-up by earlier entrants. Skipped
optional content predicts larger declines for missable and grind trophies
than for story trophies. Grind trophies decline slightly more, a difference
that depends on the labels, and missable trophies do not. Stopping early
predicts deepening along the main story. Every list-order estimate points that
way, but only one post hoc variant is statistically significant, and list
position cannot be separated from how commonly each trophy was earned. Aggregate rates leave all
three open.

Across games, shorter games lose more, and this association halves but
remains once audience growth is held fixed. More multiplayer content also goes
with less dilution, but six multiplayer-heavy games carry this association,
and it shrinks and turns imprecise once audience growth is held fixed. Other
people may themselves be content \cite{park2017achievement}, or multiplayer
games may draw different entrants, and aggregate rates cannot tell these
apart. For researchers, platform and tracker rates cannot stand in for each
other after catalog entry, and a game's most commonly earned trophies change
least in proportion.

\begin{table*}
\caption{What each element of the illustrative display reports. The findings
support the reporting requirement; the benefit to players is a hypothesis
that this study does not test.}
\label{tab:display}
\Description{Three rows link display elements to evidence, reporting requirements, and
untested benefits. Population labels identify who counts toward each rate,
dates show when rates were observed, and a timeline shows catalog history. The
last column lists hypotheses about how players might judge rarity, compare
rates, or attribute rarity to difficulty.}
\small
\centering
\begin{tabular}{l>{\raggedright\arraybackslash}p{0.27\linewidth}>{\raggedright\arraybackslash}p{0.2\linewidth}>{\raggedright\arraybackslash}p{0.23\linewidth}}
\toprule
Element & Finding & Supported requirement & Untested benefit \\
\midrule
Population labels & Platform and tracker populations lose different shares at entry (Section~\ref{sec:who}) & A rate names the population it was computed over & A label changes how rare a player judges a trophy to be \\
Observation dates & Rates are dated captures, and the decline appears within 90 days (Sections~\ref{sec:shock} and~\ref{sec:limits}) & A rate carries its observation date & Readers compare rates captured at the same time \\
Distribution strip & The decline persists in the catalog and after exit (Section~\ref{sec:shock}) & A rate carries the game's distribution history & The strip reduces attributions of rarity to difficulty \\
\bottomrule
\end{tabular}
\end{table*}

\subsection{Design Implications}
\begin{figure}
  \centering
  \includegraphics[width=\linewidth]{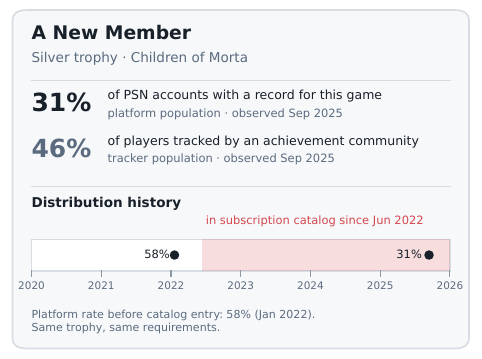}%
  \Description{Illustrative trophy card for A New
  Member, a Silver trophy in Children of Morta. Two rates are shown with
  their populations and observation dates: 31 percent of PSN accounts with
  a record for the game, and 46 percent of players tracked by an achievement
  community, both observed September 2025. Below, a distribution-history
  strip from 2020 to 2026 shades the period since June 2022 as in a
  subscription catalog and marks the platform rate at 58 percent before
  entry and 31 percent now.}
  \caption{Illustrative population- and history-aware rarity display, using
  the observed rates for one Children of Morta trophy. The tracker rate is
  shown alongside the platform rate with its own population label, and the
  distribution strip records catalog entry and the pre-entry platform rate.
  The card shows one trophy, whose rates differ from the game-level means in
  Section~\ref{sec:validity}. Not evaluated with
  players.}
  \label{fig:mockup}
\end{figure}

For designers, a decline in completion after catalog entry does not by
itself establish a design failure, and rarity-based reward systems need a
population-specific reading.
Figure~\ref{fig:mockup} is an illustrative display of the three parts of a
reportable rate (Section~\ref{sec:validity}). It is a static trophy card filled
with the observed rates for one Children of Morta trophy, and we keep it static
because the findings concern what a displayed rate must report and say nothing
about how players interact with it.
Table~\ref{tab:display} ties each element of the card to the finding behind
it and separates the reporting requirement, which the findings support, from
the benefit to players, which is a hypothesis. The card shows the platform and
the tracker rate with their population labels, because neither is a corrected
version of the other. Its distribution strip is meant to let a reader see
that the trophy became rarer after the game entered a catalog, instead of
reading the lower rate as a sign that the trophy became harder. A display could also change the
denominator itself. A minimum-playtime threshold, as players have
proposed \cite{resetera2022rare}, a recorded-launch threshold, or rates by acquisition channel would each select a different population, and none would yield a universally
correct measure of difficulty or engagement. The card has not been evaluated with players, and
whether trophy hunters and casual players respond to it differently is a
further hypothesis.

\subsection{Archival Methods for Platform Research}
Platforms rarely cooperate with retrospective questions about their own decisions, and the
data to answer them are routinely overwritten. Our pipeline works around both
problems. It needs no platform access and recovers overwritten rates from archived
captures.
The code that accompanies this paper covers every step, from the crawlers
that rebuild the panel from the Wayback Machine to the script that re-runs
every analysis and checks its output against the reported results. The pipeline transfers wherever a public
per-item metric, a community mirror that the Wayback Machine captures, and a
dated treatment history rebuilt from archived lists coexist.

\section{Limitations and Ethics}
\label{sec:limits}
Our data are aggregate. We observe rates and site-level audience counts. Individuals, licenses,
downloads, launches, sessions, and playtime are unobserved. The rank
profile does not identify any entrant's completion path, the tracker contrast
does not separate skill, motivation, time available, and the site's inclusion
rules, and tracked-audience tallies measure growth in a selective audience. Adjusting a moderator for tracked-audience growth (Table~\ref{tab:moderators})
therefore does not remove its association with the platform-wide influx. Because neither platform documents what registers an account
(Section~\ref{sec:metrics}), a zero-unlock entrant cannot be labeled an
unlaunched claimer. A change in the platform's computation would move matched
controls as well, whose drift is $-0.11$pp.

We select games for analysis only if their trophy pages were archived after
entry. On
PlayStation, we identify 131 of 570 linked paid entries (23.0\%), of which
$52${} form the primary frame. These 131 are 13.7\% of the 959
catalog titles. On Xbox, we identify $24${} of
587 eligible first additions.
Reweighting the analytic sample to resemble the 341 matched games with a
pre-entry capture leaves the estimate nearly unchanged,
but it cannot reach the remaining 229 linked
entries, which lack a matched control or a pre-entry capture. An
omitted-game mean DiD of $+1.09$pp would make the average over the 570
paid entries zero ($131
\times 3.65\,\mathrm{pp} / 439$, where $-3.65$pp is the mean game-level DiD of
Figure~\ref{fig:gamedid}), and one of $+0.59$pp would do so over all 943 catalog titles that are
neither free-to-play nor day-one entries. The coefficients describe archive-supported matched cohorts
and do not extend to the full catalog. Weighting on pre-entry features cannot correct selection on attention that
entry itself draws, and we therefore checked the capture record (Supplementary
Section~S7). Against never-catalog games at
the same date with a similar capture count in the prior year, treated games are
more often captured in the 30 to 400 days after entry ($41\%$ against $21\%$),
and they already were in the same window after a placebo date 431 days before
entry ($68\%$ against $42\%$). The excess predates entry and does not grow
after it. Within the analytic sample, games captured more often after entry
declined more and gained more tracked audience, which raises the possibility
that entries left out for lack of a usable capture in that window declined
less. Fifteen of them were captured 401 to 800 days after entry and decline
clearly. The 11 first exposures among them do not differ detectably from
analytic first-exposure cohorts captured then, though the samples are small
(Supplementary Section~S7).

Capture dates are not observation dates. A tracker page displays the value
the site last pulled from the platform, and sites may refresh popular pages
more often, which would hold control pages stale and overstate the contrast.
The fixed control trophy sets of Section~\ref{sec:robust} imply an organic decline of about $-0.2$pp
over a 192-day window against the observed $-0.11$pp. If staleness explains the
gap between the two, it overstates the contrast by about $0.1$pp. Lag
also blurs timing, and the 90-day estimate bounds when the decline became visible on the tracker
page, which can trail the platform. Catalog entry is measured more coarsely
than completion rates. The catalog sources are English-language third-party
lists joined at the title or slug level, departed titles are dated from
monthly captures, and we observe no account's country, plan, or
entitlement. The estimand is therefore the change associated with an observed title-list
entry.

Prior-exposure flags rest on title matching against archived and published
lists. Exposure the lists miss, including channels we could not audit such as
console bundles, regional promotions, and time-limited trials, would bias the
estimate toward zero if it reached analytic games, on Xbox as well, where the
Games with Gold history is also a title match.

Catalog selection is not random. Matching targets observed pre-entry
completion, age, genres, and archived content indicators, and the largest
absolute SMDs are $0.13$ in the PlayStation full frame, $0.29$ in the primary
frame, and $0.29$ on Xbox (Table~\ref{tab:balance}). It cannot balance
unobserved marketing, promotions, publisher strategy, or
anticipated demand. Adjusting for age, audience, and completion
gives $-6.06$pp in the primary frame (Table~\ref{tab:robust}). The pre-entry placebo detects a
divergence of about a ninth of the entry estimate on the same full-frame
cohorts and none in the primary frame. The placebo covers only cohorts with long archival histories (19 of
52 and 83 of 131), and no pre-period test can rule out shocks timed to a game's own entry, such as
promotions or patches. Conditional parallel trends remains an identifying
assumption, and we interpret the coefficients as quasi-experimental associations and read
them causally only under it. Because the two platforms' rates are computed over different populations, the
gap between their estimates does not compare the two player communities.

The trophy flags come from a community of players and can carry errors. They
also cover only part of the typology. Of the trophies on completely flagged
pages, $39\%$ carry no flag that maps to a type, and the site has no flag for
execution challenges such as no-death runs, which leaves the skill category
narrow.
Most multiplayer disagreements with the held-out coding involve online
cooperative trophies that can also be earned alone, and counting these as single-player leaves the
multiplayer-share association unchanged (Supplementary Section~S7). The
type-based results and the list-position test remain exploratory.

All data are public aggregates about games, and no individual
player is identified or identifiable. Rates and catalog histories come from
the Wayback Machine. TrueTrophies' public flag pages were read once from the
live site at one request per 15 seconds. The distortions we document could in
principle guide manipulation, such as farming rarity, and we judge this risk
minimal relative to the transparency value. The forum threads we cite are public
documents, and we quote at most a phrase and name no individual posters.

\section{Conclusion}
Achievement completion rates are population-dependent measures. Archives support
131 of 570 paid PlayStation catalog entries linked to a trophy list. In the
$52${} of them at a game's first subscription exposure, entry is associated with a
$-7.10$pp{} change in completion, with a same-direction Xbox replication. The decline is visible within 90 days, widens further in games
observed again years later while still in the catalog, and, on PlayStation,
shows no detectable rebound after exit. Because trophies cannot be un-earned and the one documented
account removal raises rates, the decline implies entrants with below-average
attainment. Their arrival coincides with
catalog entry, tracker populations lose less, and the proportional decline is smaller for
a game's most commonly earned trophies. The loss
also falls unevenly across games and is larger where the tracked audience grew more.
Completion rates should therefore be reported with the populations,
observation dates, and distribution histories they represent. We leave to future
work how players perceive these changes and whether a display like the one
we propose alters their judgments.

\begin{acks}
\textbf{Use of generative AI.} The author used Claude and OpenAI Codex to
assist with writing code and verifying the analyses. The author also used
multiple large language models to classify trophies and achievements and
to assess agreement across models (Supplementary Section~S2).
\end{acks}

\bibliographystyle{ACM-Reference-Format}
\bibliography{refs}

\end{document}